\documentclass[aps,12pt, preprint, notitlepage, superscriptaddress]{revtex4-2}

\makeatletter
\def\@hangfrom@section#1#2#3{\normalsize\@hangfrom{#1#2}#3}%
\def\@hangfroms@section#1#2{\normalsize#1#2}%
\makeatother

\RequirePackage[usenames, dvipsnames, x11names]{xcolor}
\usepackage{amsmath,amsfonts,amssymb,bm}
\usepackage{graphicx,color,soul}
\usepackage{dsfont}
\usepackage{enumerate}
\usepackage{multirow}

\usepackage{easyReview}

\usepackage[none]{hyphenat} 
\usepackage{tabularx}
\usepackage{booktabs}
\newcommand{\angstrom}{\textup{\AA}}

\usepackage{hyperref}
\hypersetup{colorlinks=true,
                    linkcolor=blue,
                    urlcolor=blue,
                    citecolor=blue}

\renewcommand{\addcontentsline}[3]{}

\begin{document}
\raggedbottom
\setlength{\emergencystretch}{2em}

\title{The paramagnetic Mott transition and distinct local and nonlocal dynamics in Ni$_4$Nb$_2$O$_9$}

\author{Rong Mu}
\affiliation{State Key Laboratory of Quantum Functional Materials, ShanghaiTech University, Shanghai 201210, China}
\affiliation{School of Physical Science and Technology, ShanghaiTech University, Shanghai 201210, China}
\author{Xiao-Qun Wang}
\author{Hai-Qing Lin}
\affiliation{School of Physics, Zhejiang University, Hangzhou 310027, Zhejiang, China}
\author{Gang Li}
\email{ligang@shanghaitech.edu.cn}
\affiliation{State Key Laboratory of Quantum Functional Materials, ShanghaiTech University, Shanghai 201210, China}
\affiliation{School of Physical Science and Technology, ShanghaiTech University, Shanghai 201210, China}
\affiliation{ShanghaiTech Laboratory of Topological Physics, ShanghaiTech University 201210, China}
\date{\today}

\begin{abstract}
Quantum magnets with multiple magnetic sublattices offer a platform for investigating how local correlations, orbital degeneracy, and frustration combine to shape magnetic order. Ni$_4$Nb$_2$O$_9$ is an $S=1$ compound containing two sublattices of chemically identical Ni$^{2+}$ ions with similar Ni--O coordination environments but different Ni--Ni networks.
The compound orders ferrimagnetically below 76~K and exhibits magnetization reversal, with a compensation point near 33~K. We theoretically investigate its high-temperature paramagnetic phase and identify a Mott insulating state associated with the half-filled Ni $e_g$ manifold. We also examine the collective magnetic response to determine how the two sublattices contribute to the tendency toward magnetic order.
The two Ni sublattices have nearly identical local self-energies, yet their magnetic susceptibilities exhibit distinct momentum dependences.
These results indicate that the different Ni--Ni networks support inequivalent nonlocal magnetic responses despite comparable local electronic correlations. The calculated sublattice-selective magnetic instability favors antiparallel sublattice polarization, consistent with the ferrimagnetic structure observed at low temperature. 
Ni$_4$Nb$_2$O$_9$, thus, links Mott localization with magnetic compensation and illustrates how distinct collective spin responses can develop in sublattices with the same nominal valence and chemically identical magnetic ions.
\end{abstract}

\maketitle
\newpage

\section{Introduction}
Materials with multiple magnetic sublattices can host distinct electronic and magnetic responses that depend jointly on local correlations and the exchange pathways linking the sublattices. Their collective behavior cannot, in general, be inferred from an isolated site or from the net magnetization alone \cite{Neel1948,Smejkal2022}. Frustrated quantum magnets show that strongly correlated local moments can persist even when geometric frustration and quantum fluctuations suppress long-range order \cite{Balents2010,SavaryBalents2017}. 
Candidate spin-liquid materials include herbertsmithite, $\alpha$-RuCl$_3$, NaYbO$_2$, and YbMgGaO$_4$ \cite{Han2012,Banerjee2016,Bordelon2019,Li2015YbMgGaO4}. 
Multiple magnetic sublattices can also support frustration and, thus, quantum disorder, as in Ba$_3$NiIr$_2$O$_9$, where magnetically active Ni and Ir sublattices exhibit spin-liquid behavior down to at least 100~mK \cite{Kumar2021}. 
Sublattice frustration provides another route to a quantum spin liquid in the three-dimensional $S=1/2$ compound Y$_3$Cu$_2$Sb$_3$O$_{14}$, where two inequivalent Cu sublattices, each forming an edge-sharing triangular lattice, show persistent spin dynamics down to 0.077~K without long-range order \cite{Nandi2026}. 
Their distinct oxygen coordination and opposite crystal-field splittings further produce site-selective band renormalization and competing magnetic instabilities~\cite{ZhouLi2026}. In ordered magnets, sublattice moments can instead compensate to leave a small or vanishing net momen~\cite{Neel1948}, a property relevant to spintronic and magnonic applications \cite{Jungwirth2016,Serga2010}. 
Altermagnets further show that compensated order need not imply spin-degenerate bands \cite{Smejkal2022}. 
These examples raise a common question: how do the local electronic properties of magnetic sublattices determine their collective response? 
Coulomb interactions and ligand fields set orbital occupation and localization, while hopping and exchange shape momentum-dependent spin correlations \cite{Hubbard1963,Kanamori1963,Anderson1950}. 
These ingredients usually vary together, obscuring their separate roles in metal-insulator transitions and correlated magnetism \cite{Imada1998,Zaanen1985}. 
Systems with similar local environments but different magnetic networks provide a way to separate these contributions and test whether comparable local correlations can support inequivalent collective spin dynamics.

Ni$_4$Nb$_2$O$_9$ offers an $S=1$ realization of this setting with only one magnetic element. It adopts an orthorhombic structure \cite{Wichmann1986,Martin2024b}, unlike the related trigonal $A_4B_2O_9$ compounds (A = Co, Mn, Fe; B = Nb, Ta), which exhibit antiferromagnetic order and pronounced magnetoelectric responses \cite{Solovyev2016,Matsumoto2019,Deng2022,Maignan2018a,Panja2018}. Its two crystallographically inequivalent Ni sites have comparable mean Ni--O bond lengths but different angular distortions and Ni--Ni connectivities. Ni1 forms a distorted honeycomb network, whereas Ni2 forms buckled zigzag chains connected into ribbons. Below $T_N\simeq76$~K, the two sublattices order ferromagnetically within each network and couple antiferromagnetically to one another \cite{Ehrenberg1995,Tailleur2020}. Their unequal ordered moments \cite{Sannigrahi2025} evolve differently with temperature and cancel at a compensation point near 33~K. This behavior is accompanied by magnetization reversal \cite{Bolletta2022,Martin2024a} and exchange bias \cite{Fita2025}, while the magnetic symmetry forbids a linear magnetoelectric effect \cite{Tailleur2020}. Because both sublattices contain chemically identical Ni$^{2+}$ ($3d^8$) ions, the unequal moments must originate in their local environments and lattice connectivity rather than different nominal valences. The compound thus allows the electronic origin of localization and the collective origin of sublattice magnetism to be examined within the same chemical system.

Although the ordered state has received considerable attention, the high-temperature paramagnetic phase from which it develops remains less well understood. Conductivity measurements on undoped Ni$_4$Nb$_2$O$_9$ reveal thermally activated transport over 773--1473~K, far above $T_N$, with activation energies of 1.33 and 1.49~eV in two temperature regimes \cite{Shtin2010}. These measurements establish nonmetallic transport at high temperature, although the mixed ionic--electronic conductivity does not by itself identify the microscopic origin of electronic localization. Earlier DFT+$U$ calculations predict an insulating ferrimagnetic ground state \cite{Singh2025}, but the electronic character of the paramagnetic phase remains unresolved. Establishing whether local correlations can sustain an insulating state without long-range magnetic order is therefore essential to understanding the relation between localization and ferrimagnetism. Here we combine density-functional theory (DFT), dynamical mean-field theory (DMFT), and a Wannier-based random-phase approximation (RPA) for the magnetic susceptibility. Calculation details are given in Appendix~\ref{app:methods}. We identify a paramagnetic Mott state associated with the half-filled Ni $e_g$ manifold, with nearly identical local self-energies on the two Ni sublattices. Their momentum-dependent magnetic susceptibilities nevertheless differ, revealing distinct collective responses despite comparable local correlation effects. This contrast connects the common localization scale to the similar Ni--O environments and the inequivalent magnetic responses to the different Ni--Ni networks. By distinguishing these local and nonlocal contributions, our results provide a basis for comparing site-resolved spectroscopy with neutron scattering and for understanding how electronic localization coexists with sublattice-dependent magnetism in compensated magnetic materials.

\section{Results}

\subsection{Sublattice structure and crystal-field splitting}
\begin{figure}[htbp]
\includegraphics[width=0.9\linewidth]{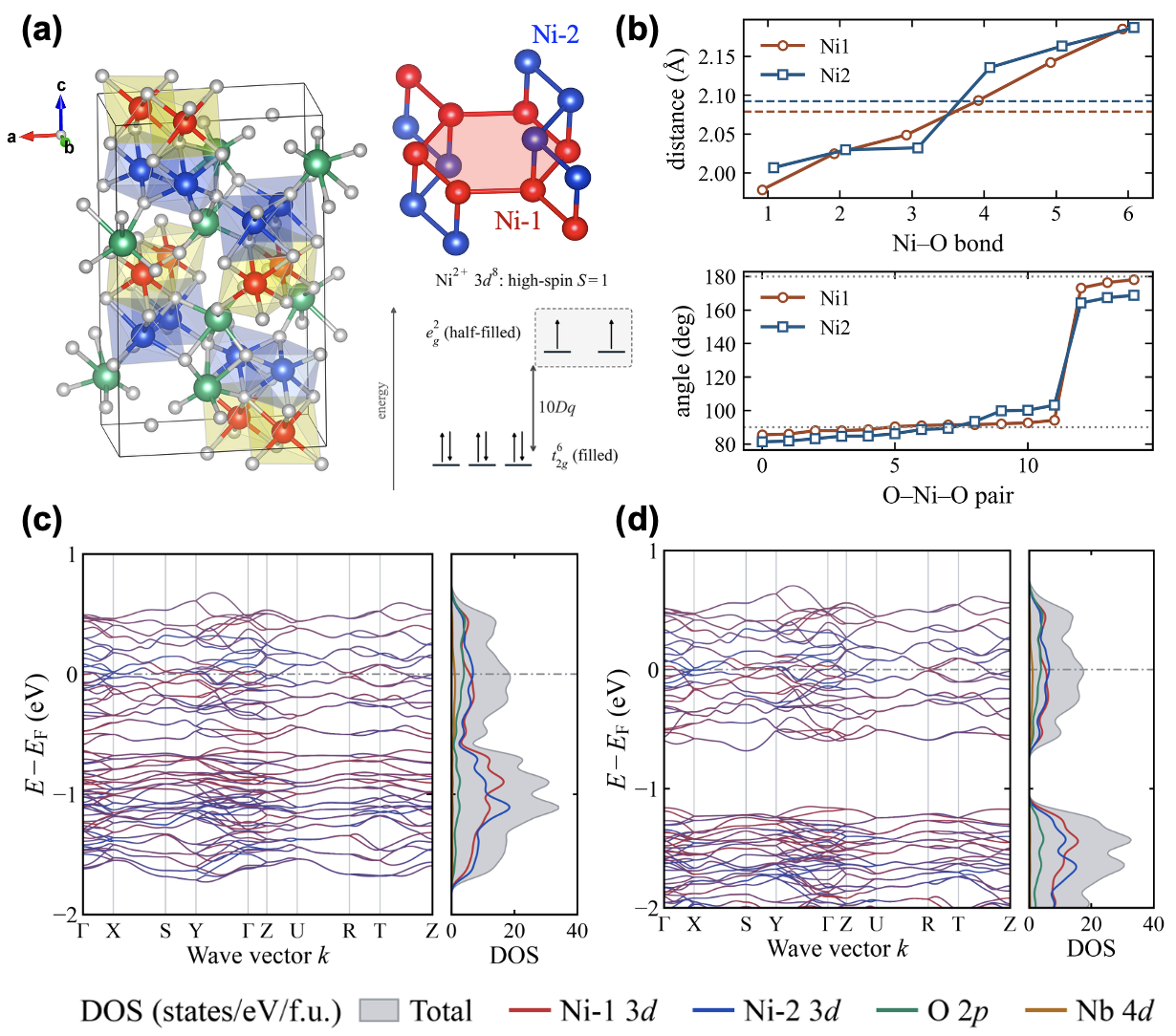}
\caption{\textbf{Crystal structure, local Ni environments, and DFT electronic structure of Ni$_4$Nb$_2$O$_9$.} \textbf{(a)} Polyhedral view of the $Pbcn$ structure with the two Ni sublattices, Ni1 (red) and Ni2 (blue), the local NiO$_6$ coordination, and the schematic Ni $3d$ crystal-field splitting and $t_{2g}^6e_g^2$ occupancy. 
\textbf{(b)} Ni--O bond lengths and O--Ni--O angles for Ni1 and Ni2. \textbf{(c,d)} Nonmagnetic DFT and nonmagnetic DFT+$U$ ($U-J=2$ eV) band structures, respectively, and their corresponding densities of states. 
The gray shading represents the total density of states (DOS); red, blue, green, and gold curves denote the Ni1 $3d$, Ni2 $3d$, O $2p$, and Nb $4d$ contributions.}
\label{Figure-1}
\end{figure}

Ni$_4$Nb$_2$O$_9$ crystallizes in the orthorhombic $Pbcn$ structure (No. 60), with four formula units per primitive cell. The lattice parameters are $a=8.718$~\angstrom, $b=5.074$~\angstrom, and $c=14.299$~\angstrom \cite{Wichmann1986,Tailleur2020}. Its 16 Ni atoms occupy two independent $8d$ orbits, denoted Ni1 and Ni2. 
The Ni1O$_6$ octahedra have more regular O--Ni--O angles and share edges within a nearly planar, distorted honeycomb network. The more strongly distorted Ni2O$_6$ octahedra form buckled zigzag chains, with additional links connecting the chains into ribbons. Face-sharing Ni1O$_6$/Ni2O$_6$ octahedra connect the two sublattices, while NbO$_6$ octahedra occupy the intervening space and complete the framework [Fig.~\ref{Figure-1}\textbf{(a)}]. Despite the different Ni--Ni networks, the mean Ni--O bond lengths are comparable at the two sites [Fig.~\ref{Figure-1}\textbf{(b)}].
At Ni1, the Ni--O distances span 1.98--2.19~\angstrom\, with a mean of 2.08~\angstrom. The cis O--Ni--O angles range from $85.5^\circ$ to $94.2^\circ$, and the trans angles range from $173^\circ$ to $178^\circ$. At Ni2, the corresponding bond lengths span 2.01--2.19~\angstrom\, with a mean of 2.09~\angstrom. Its cis angles cover a broader range, $81.3^\circ$--$103.2^\circ$, and its trans angles lie between $164^\circ$ and $169^\circ$. Both sites contain formally Ni$^{2+}$ ($3d^8$, $S=1$) ions in octahedral oxygen coordination \cite{Sannigrahi2025}.
The $t_{2g}$ shell is filled, while the two $e_g$ orbitals, $d_{z^2}$ and $d_{x^2-y^2}$, contain one electron each in the nominal ionic configuration. The half-filled $e_g$ manifold therefore provides the low-energy orbital space for the correlated-electron model.

The nonmagnetic DFT band structure supports this orbital assignment [Fig.~\ref{Figure-1}\textbf{(c)}]. Bands with $e_g$ character from both Ni1 (red) and Ni2 (blue) cross the Fermi level, giving a metallic state. The detailed dispersions differ slightly between the sites, but both retain the same overall $t_{2g}$--$e_g$ separation and half-filled $e_g$ configuration. These common local features coexist with different lattice connectivity and motivate a comparison of the local electronic dynamics and nonlocal magnetic response.
The metallic solution motivates a closer examination of the high-temperature activated transport reported experimentally \cite{Shtin2010}. Previous DFT+$U$ calculations obtained an indirect gap of approximately 2.7~eV for the ferrimagnetic ground state \cite{Singh2025}, whereas our nonmagnetic DFT+$U$ calculation at the chosen interaction strength remains metallic [Fig.~\ref{Figure-1}\textbf{(d)}]. For $U-J=2$ eV, this static treatment increases the $t_{2g}$--$e_g$ separation but does not produce an insulating gap within the $e_g$ manifold. These results motivate a dynamical treatment of correlations in the paramagnetic phase.

\subsection{High-temperature Mott transition and local dynamics}
To test whether local correlations produce a Mott insulator in the high-temperature paramagnetic phase, we applied DMFT to an effective Wannier model. The model was downfolded from the DFT bands and includes the $e_g$ orbitals of both Ni sublattices.
The different Ni--Ni networks produce a small difference between the $e_g$ bandwidths of Ni1 and Ni2, which could in principle affect their local correlation strengths.
We therefore treated Ni1 and Ni2 as distinct correlated sites, each with an independently determined impurity self-energy. No equality between their self-energies was imposed in the DMFT calculation. More computational details are given in Appendix~\ref{app:methods}.
Figure~\ref{Figure-2} presents the resulting momentum- and site-resolved spectral functions, together with the impurity self-energies and the quantities used to locate the transition.

\begin{figure}[htbp]
\includegraphics[width=0.9\linewidth]{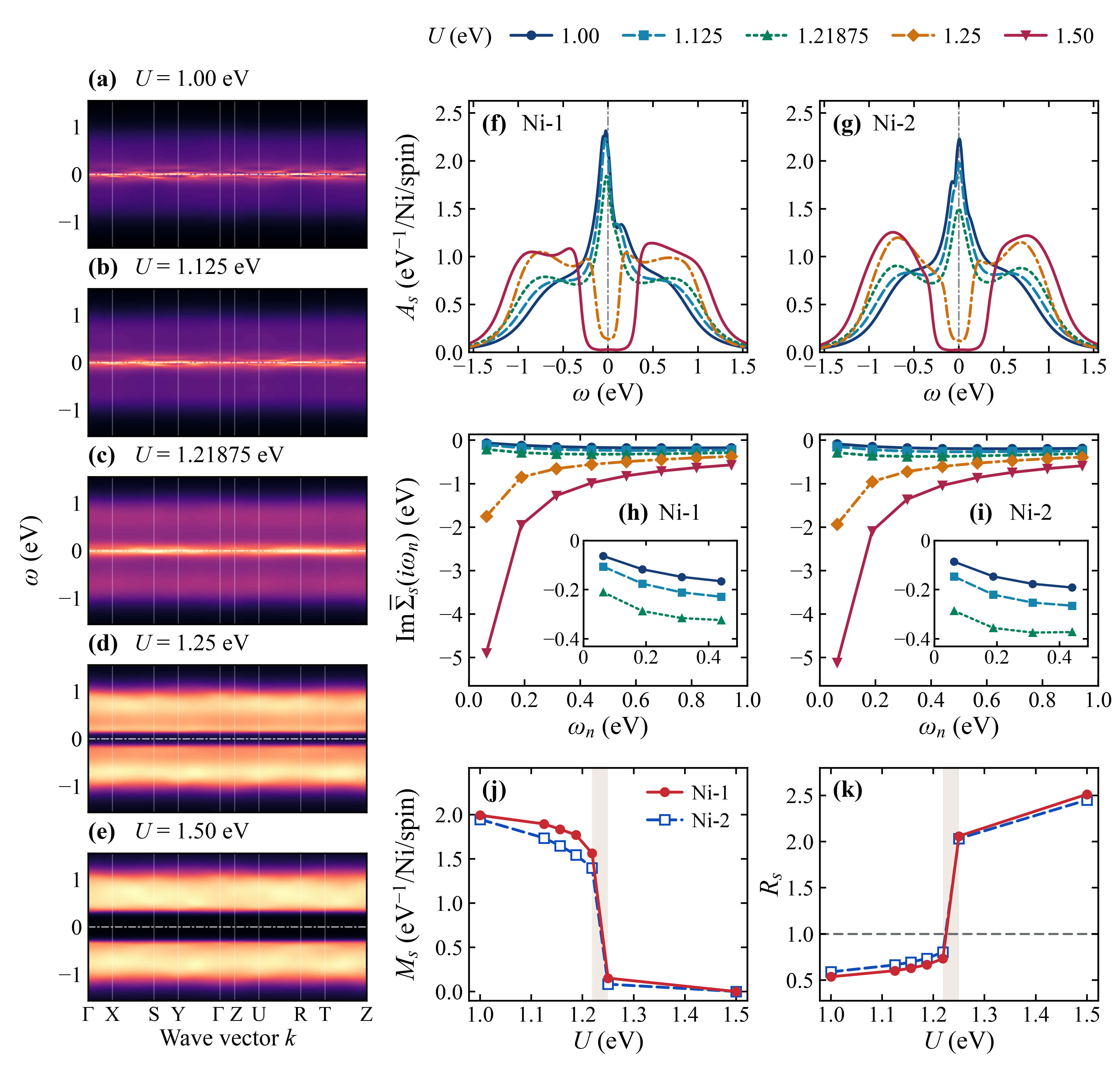}
\caption{\textbf{Comparable local electronic dynamics from DMFT for Ni$_4$Nb$_2$O$_9$.} \textbf{(a--e)} Momentum-resolved spectral functions $A(\mathbf{k},\omega)$ at $U=1.00$, 1.125, 1.21875, 1.25, and 1.50~eV reveal a correlation-driven Mott transition. 
\textbf{(f,g)} Site-resolved spectral functions $A_s(\omega)$ for Ni1 and Ni2. \textbf{(h,i)} Imaginary part of the impurity self-energy, $-\mathrm{Im}\overline{\Sigma}_s(i\omega_n)$, for Ni1 and Ni2. \textbf{(j)} $M_s$ and \textbf{(k)} $R_s$, defined in the main text, locate nearly identical critical interactions $U_c$ for the two sublattices. The shaded region marks the paramagnetic Mott transition.}
\label{Figure-2}
\end{figure}

With increasing interaction strength, the momentum-resolved spectra gradually lose weight at the Fermi level and redistribute it to higher binding energies [Fig.~\ref{Figure-2}\textbf{(a--e)}]. 
A gap develops at $U\approx 1.23$ eV, marking the onset of the paramagnetic Mott insulating state.
Further increases in $U$ enlarges the gap size and separate the occupied and unoccupied spectral weight more clearly.
The site-resolved spectra in Fig.~\ref{Figure-2}\textbf{(f,g)} show how each sublattice contributes to this transition. Ni1 and Ni2 display very similar spectral evolution and become insulating at nearly the same critical interaction $U_c$.
To estimate the low-energy spectral weight without analytic continuation, we evaluated $M_s=-\beta\operatorname{Tr}G_s(\beta/2)/\pi$. This quantity approximates the zero-frequency density of states and changes sharply near $U_c\approx1.23$ eV [Fig.~\ref{Figure-2}\textbf{(j)}]. Its dependence on $U$ is nearly identical for the two sublattices.
The impurity self-energies provide a further indication of localization [Fig.~\ref{Figure-2}\textbf{(h,i)}]. At small $U$, their imaginary parts approach zero toward low Matsubara frequency. At large $U$, they instead develop the low-frequency divergence characteristic of a half-filled Mott insulator.
We further characterize this change using $R_s=\operatorname{Im}\overline{\Sigma}_s(i\omega_0)/\operatorname{Im}\overline{\Sigma}_s(i\omega_1)$, which compares the self-energy at the two lowest Matsubara frequencies. Here $s$ labels the Ni sublattice; the trace in $M_s$ denotes an orbital sum, and the overbar in $\overline{\Sigma}_s$ denotes an orbital average.
The critical interaction inferred from $R_s$ [Fig.~\ref{Figure-2}\textbf{(k)}] agrees with that obtained from $M_s$. Both indicators are also consistent with the gap opening in the momentum-resolved spectra and the depletion of the local density of states.
Taken together, the spectra, self-energies, and low-energy indicators identify an interaction-driven Mott transition within the high-temperature paramagnetic calculation.
The two sites reach this transition at nearly the same $U_c$, despite their independently determined self-energies and slightly different $e_g$ bandwidths. Their local electronic dynamics are therefore comparable over the interaction range examined. This result is consistent with the similarity of their Ni--O coordination environments, even though their Ni--Ni networks differ substantially.

\subsection{Collective magnetic instability and distinct nonlocal dynamics}
The DMFT results identify a common localization scale for Ni1 and Ni2, with nearly identical critical interactions even when the two sites are treated independently.
Collective magnetic correlations also depend on propagation between sites and can therefore distinguish networks with similar local electronic properties.
To examine this distinction, we calculated the collective spin susceptibility within the random-phase approximation (RPA). The calculation uses the same tight-binding model with 32 Ni $e_g$ orbitals and a restriction to onsite orbital-pair channels to reduce the numerical cost. 
We refer to this restriction as the site-diagonal approximation and its implementation is described in Appendix~\ref{app:methods}.
We then projected the response onto the two Ni sublattices by summing the appropriate site and orbital contributions within each group. This projection gives the $2\times 2$ RPA susceptibility matrix
\begin{align}
\chi_s(q) = 
\begin{pmatrix}
\chi_{11}(q) & \chi_{12}(q) \cr
\chi_{21}(q) & \chi_{22}(q)
\end{pmatrix}\;.
\end{align}
The combinations $\chi_\pm=\chi_{11}+\chi_{22}\pm2\operatorname{Re}\chi_{12}$ describe the responses to fields applied parallel or antiparallel on the two sublattices. They therefore probe fluctuations of the sum and difference of the sublattice spins, respectively.

\begin{figure}[htbp]
\includegraphics[width=0.9\linewidth]{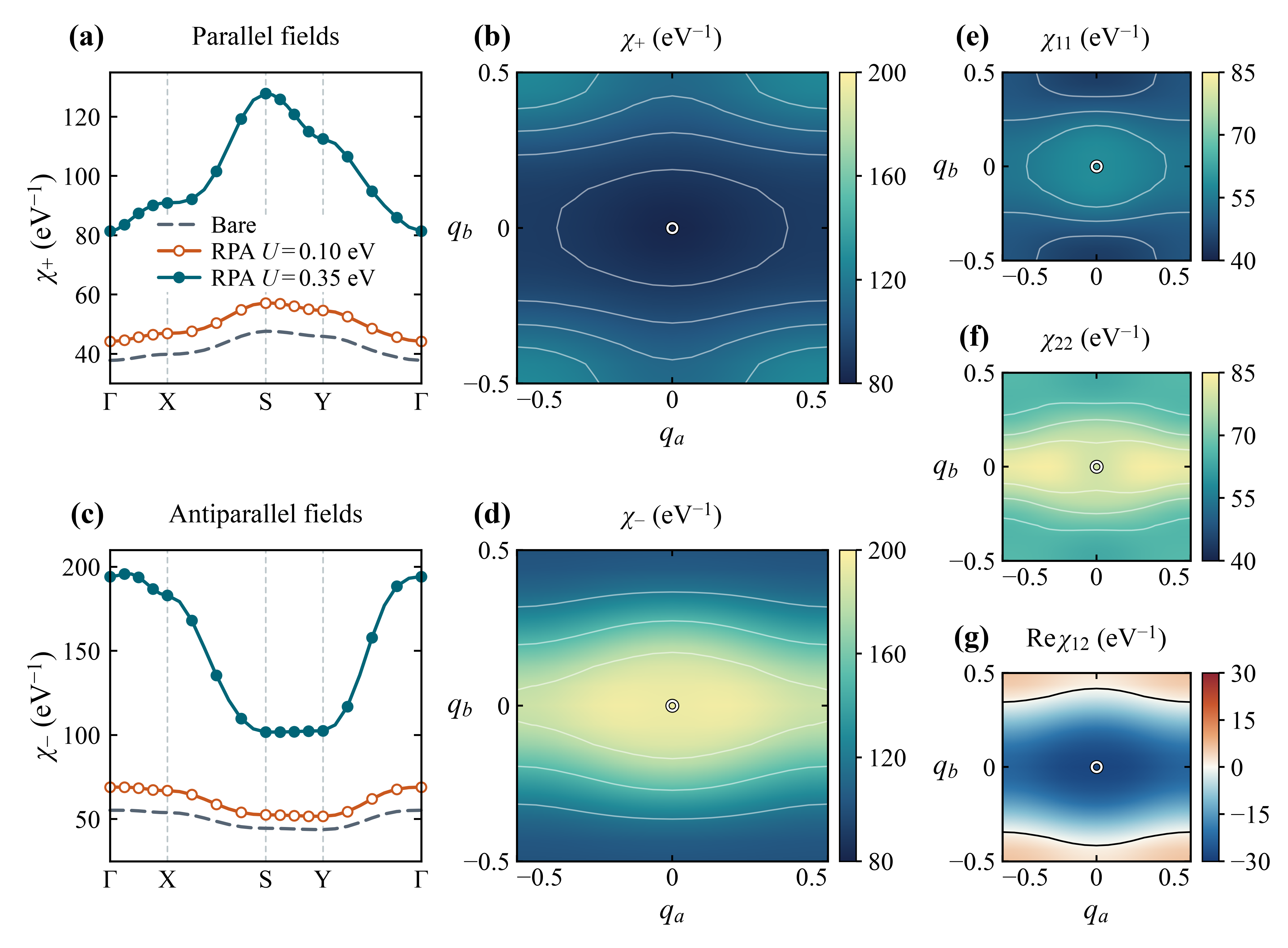}
\caption{\textbf{RPA spin susceptibility of Ni$_4$Nb$_2$O$_9$.} \textbf{(a,c)} Bare and RPA susceptibilities in the parallel ($\chi_+$) and antiparallel ($\chi_-$) field channels along high-symmetry lines for $U=0.10$ and 0.35~eV. \textbf{(b,d)} Corresponding two-dimensional maps in the $q_a$--$q_b$ plane. 
\textbf{(e--g)} Sublattice-resolved susceptibilities $\chi_{11}$, $\chi_{22}$, and $\mathrm{Re}\,\chi_{12}$ in the two-sublattice basis.}
\label{Figure-3}
\end{figure}

Figure~\ref{Figure-3}\textbf{(a,c)} compares the two field-response channels at different interaction strengths. The RPA susceptibility retains the main momentum dependence of the bare response, while its amplitude increases substantially with $U$. The uniform-field channel $\chi_+$ peaks near the Brillouin-zone corner $S$, whereas the staggered-field channel $\chi_-$ is largest near $\Gamma$. These peak positions identify the spatial modulation favored in each probing channel, but do not by themselves determine the relative orientation of the two sublattice magnetizations.
The individual matrix elements provide more direct information about the sublattice response [Fig.~\ref{Figure-3}\textbf{(e--g)}]. 
The diagonal component $\chi_{11}$ is enhanced around $\Gamma$, while $\chi_{22}$ exhibits a broader enhancement along $q_b\simeq0$, with weaker variation along $q_a$, consistent with the honeycomb structure of Ni1 sublattice but chain-like structure of Ni2 sublattice. 
Given that the two-dimensional susceptibility $\chi_{11}$ and the one-dimensional $\chi_{22}$ both peak at $q=0$, spins are long-range ferromagnetic ordered inside each sublattice. 
Their relative response is encoded in the cross component: $\chi_{21}=\partial M_2/\partial h_1$ describes the magnetization induced on Ni2 by a field applied to Ni1. 
The negative $\chi_{12}=\chi_{21}$ at $\Gamma$ and large positive value at zone corner indicate that the induced Ni1 and Ni2 magnetizations point in opposite directions. The strongly negative cross response near $\Gamma$ consequently enhances $\chi_-$ and suppresses $\chi_+$ in this region [Fig.~\ref{Figure-3}\textbf{(b,d)}]. These features support a tendency toward antiparallel sublattice polarization, consistent with the opposing sublattice moments in the observed ferrimagnetic structure. 
The diagonal susceptibilities differ despite the nearly identical local DMFT self-energies. This comparison points to the different Ni--Ni networks as the origin of the contrasting collective response. The similar Ni--O coordination environments, by comparison, are consistent with the common local correlation scale found in DMFT.

\section{Discussion and conclusions}
The paramagnetic Mott state and the calculated magnetic instability together provide a unified microscopic picture of the high-temperature electronic structure and of the symmetry-breaking transition to the magnetically ordered state at low temperature. This picture offers a correlation-based interpretation of the experimentally observed high-temperature activated transport \cite{Shtin2010} and is consistent with the compensated ferrimagnetic order \cite{Ehrenberg1995,Tailleur2020}.
First, we propose that the high-temperature paramagnetic phase of Ni$_4$Nb$_2$O$_9$ is a Mott insulator governed by local correlations in the half-filled Ni $e_g$ manifold. The nonmagnetic DFT solution is metallic, whereas DMFT opens a gap accompanied by spectral-weight transfer and a low-frequency self-energy divergence characteristic of Mott localization. 
The insulating DMFT solution is obtained at $T\simeq232$~K, well above the magnetic transition near 76~K. It therefore supports a proposed correlation-driven gap that does not require long-range magnetic order~\cite{Wu2026CrGeTe3}; the present calculations do not determine a temperature-driven metal--insulator transition. Second, we reveal distinct local and nonlocal dynamics in this system.
Despite different Ni--Ni connectivities, Ni1 and Ni2 have nearly identical local self-energies and critical interactions for the Mott transition, while their momentum-dependent magnetic susceptibilities differ substantially. The two networks thus share a local correlation scale but retain different collective spin responses, consistent with their similar Ni--O environments and inequivalent connectivity. 
The same Ni $e_g$ orbitals participate in both localization and magnetic correlations, but the two responses emphasize different aspects of the microscopic structure, i.e. local ligand fields and electronic interactions govern the Mott scale, whereas intersite hopping and lattice connectivity shape the momentum-dependent susceptibility.

The coexistence of nearly identical local dynamics and inequivalent collective magnetic responses has direct implications for measurements. Spectroscopies sensitive to the local Ni $3d$ states should reveal comparable correlations at Ni1 and Ni2, whereas magnetic scattering probes their different collective responses. 
The diagonal susceptibilities characterize the distinct momentum profiles of the two sublattices, while the negative cross-sublattice response near $\Gamma$ indicates a tendency toward antiparallel sublattice polarization and accounts for the enhancement of the staggered susceptibility channel relative to the uniform channel near $\Gamma$. 
A difference in magnetic susceptibility therefore need not imply a corresponding difference in local correlation strength. 
This distinction between local and nonlocal dynamics is relevant to the broader $A_4B_2O_9$ family \cite{Solovyev2016,Matsumoto2019,Deng2022,Maignan2018a,Panja2018}, multilayer nickelates such as La$_3$Ni$_2$O$_7$ \cite{Sun2023,Zhang2024NatPhys} and La$_4$Ni$_3$O$_{10}$ \cite{Zhu2024}, and compensated collinear magnets including altermagnets \cite{Smejkal2022,Xu2025Alter}, where local environments and lattice connectivity can be varied. 
It is likewise pertinent to cluster Mott insulators, in which intracluster correlations and intercluster hopping determine the charge gap and spin response \cite{Hu2023ClusterMott,Qu2026,Yao2020}, and to flat-band systems with enhanced nonlocal antiferromagnetic fluctuations \cite{Wu2025FlatBand}. 
Related correlated-lattice studies further show that tuning hopping connectivity can drive metal-insulator transitions and reshape magnetic order \cite{GaoX2021,Hu2024Kagome}. 
It also suggests a design principle for compensated-ferrimagnet spintronics and magnonics \cite{Kim2022,Jungwirth2016,Serga2010}, in which a small net moment, a correlation-controlled Mott gap, and sublattice-selective magnetic dynamics may be combined.

\medskip

\noindent\textbf{Acknowledgements}\par\nopagebreak[4]
\begingroup\raggedright
This work was supported by the National Key R\&D Program of China (No. 2022YFA1402703) and the National Natural Science Foundation of China (Grant Nos. 12574271 and 92365204).
Part of the calculations were performed using the HPC Platform of ShanghaiTech University Library and Information Services and the School of Physical Science and Technology.
\par\endgroup

\appendix
\section{Calculation details and parameters}\label{app:methods}

\subsection{DFT calculations}
DFT calculations were performed in the Kohn--Sham framework \cite{HohenbergKohn1964,KohnSham1965} using Quantum ESPRESSO \cite{Giannozzi2009}. We employed the PBE functional \cite{PerdewBurkeErnzerhof1996} and norm-conserving pseudopotentials to describe exchange, correlation, and the electron--ion interaction. The plane-wave cutoffs were 80 Ry for the wavefunctions and 400 Ry for the charge density. Self-consistent calculations employed an unshifted $5\times9\times3$ $k$-point mesh \cite{MonkhorstPack1976} and an electronic convergence threshold of $1.2\times10^{-8}$ Ry. Spin--orbit coupling was neglected in all calculations.
The nonmagnetic PBE density of states was evaluated on a $6\times10\times4$ $k$-point mesh using cold smearing \cite{Marzari1999} with a width of 0.020 Ry.
The nonmagnetic PBE+$U$ calculation employed the Dudarev formulation \cite{Dudarev1998}, with $U_{\mathrm{eff}}=U-J=2.0$ eV and orthogonalized atomic-orbital projectors.

\subsection{Wannier projection and DMFT}
The Wannier model for DMFT was constructed from the nonmagnetic PBE bands using Wannier90 \cite{Pizzi2020,Marzari1997}. Two Wannier orbitals were retained per Ni site, with initial projections onto Ni $d_{z^2}$ and $d_{x^2-y^2}$ states.
The orbital projections were defined using the local octahedral axes of each NiO$_6$ environment. The underlying nonmagnetic self-consistent calculation used a $4\times7\times3$ $k$-point mesh.
Both the DMFT and RPA calculations used $\beta=50$ eV$^{-1}$ ($T\simeq232$ K), $J=0.1U$, and $U'=U-2J=0.8U$. Here $U$ denotes the intra-orbital interaction in the two-orbital model~\cite{Aryasetiawan2004}.
We employed site-resolved single-site DMFT \cite{Georges1996}, representing Ni1 and Ni2 by separate two-orbital impurity problems. Symmetry-equivalent sites within each sublattice shared the corresponding impurity self-energy.
The lattice Green's function was evaluated on a $12\times12\times12$ momentum mesh spanning the first Brillouin zone.
The impurity problems were solved using the continuous-time quantum Monte Carlo algorithm \cite{Werner2006} with density-density interactions. We used the cAMF double-counting scheme \cite{CzyzykSawatzky1994} to correct for interactions included in both DFT and DMFT.
Each DMFT iteration included $10^5$ warm-up cycles followed by $3\times10^7$ Monte Carlo sampling cycles for the impurity calculation.
Real-frequency spectra were obtained by maximum-entropy analytic continuation \cite{JarrellGubernatis1996}, using an assumed error of 0.010 eV in the continuation procedure.

\subsection{RPA and magnetic susceptibility}
The magnetic susceptibility was evaluated within the RPA \cite{BickersScalapino1989,Witt2023}, starting from the two-orbital Wannier model described above.
For this calculation, the Wannier orbitals were constructed in a common crystallographic coordinate frame, rather than separate local octahedral frames.
The temperature and interaction ratios were unchanged: $\beta=50$ eV$^{-1}$ ($T\simeq232$ K), $J=0.1U$, and $U'=0.8U$. Starting from the noninteracting Green's function $G^0_{ab}(k, i\omega_n) = \left[i\omega_n + \mu - \epsilon_{a,b}(k)\right]^{-1}$,
we evaluated the particle--hole bubble to obtain the bare susceptibility $\chi^0(q,i\Omega_m)$,
\begin{align}\label{full_chi}
\chi^0_{(ab),(cd)}(q, i\Omega_m) = -\frac{T}{N}\sum_{k, n}G^0_{ac}(k+q, i\omega_n+i\Omega_m)G^0_{db}(k,i\omega_n)\;.
\end{align}
Both the internal $k$ mesh and the external $q$ mesh contained $16\times16\times4$ points. We evaluated the static response by setting the external bosonic frequency to zero.
The RPA resummation gives $\chi_s=(I-\chi^0U_s)^{-1}\chi^0$, where $U_s$ is the interaction matrix in the spin channel.
In the unrestricted orbital-pair representation, each index $a$, $b$, $c$, and $d$ runs over the 32 Wannier orbitals.
The resulting dimensions make both the storage of the susceptibility and the matrix operations required for the RPA resummation computationally demanding.
To reduce this cost, we used the locality of the interaction vertex to restrict each external orbital pair to a single Ni site. The site labels of the two pairs were retained independently.
The susceptibility was therefore represented by a $(16\times 2^2)\times(16\times 2^2)$ matrix, rather than a $32^2\times32^2$ matrix. The reduced representation contains 16 Ni sites and four orbital-pair channels per site.
The pair $(ab)$ in Eq.~\eqref{full_chi} belongs to site $i$, and the pair $(cd)$ belongs to site $j$. This restriction retains the response between distinct sites $i$ and $j$.
This restriction reduces the numerical cost by retaining onsite orbital-pair channels in Eq.~\eqref{full_chi}, while preserving the coupling between the Ni sites in the RPA matrix.
After evaluating $\chi_s$ in this 64-dimensional space, we summed the appropriate orbital and site contributions within each sublattice. The resulting $2\times2$ response has diagonal elements $\chi_{11}$ and $\chi_{22}$ and off-diagonal elements satisfying $\chi_{12}=\chi_{21}^{*}$. The uniform- and staggered-field responses then follow as $\chi_\pm=\chi_{11}+\chi_{22}\pm2\operatorname{Re}\chi_{12}$.

The two combinations probe fluctuations in the sum and difference of the sublattice spins. Their relation to uniform and staggered fields follows directly from the thermodynamic definition of susceptibility.
To derive these relations, we introduce independent fields through $H=H_0-h_1S_1-h_2S_2$, where $S_\alpha$ denotes the total spin
component on sublattice $\alpha$, summed over its sites and orbitals. Parallel and antiparallel probing fields correspond to the paths $(h_1,h_2)=(h,h)$ and $(h,-h)$, respectively.
The sublattice magnetizations and the static response matrix are defined by derivatives of the free energy,
\begin{equation}
M_\alpha=-\frac{\partial F}{\partial h_\alpha},
\qquad
\chi_{\alpha\beta}
=\frac{\partial M_\alpha}{\partial h_\beta}
=-\frac{\partial^2F}{\partial h_\beta\partial h_\alpha}.
\end{equation}
Along either field path, the chain rule gives $d/dh=\partial/\partial h_1\pm\partial/\partial h_2$. Applying this derivative twice to the free energy yields
\begin{align}
\chi_\pm
&=-\frac{d^2}{dh^2}F(h,\pm h) =-\left(
\frac{\partial^2F}{\partial h_1^2}
\pm \frac{\partial^2F}{\partial h_2\partial h_1}
\pm \frac{\partial^2F}{\partial h_1\partial h_2}
+\frac{\partial^2F}{\partial h_2^2}
\right) \nonumber\\
&=\chi_{11}+\chi_{22}\pm\chi_{12}\pm\chi_{21}.
\end{align}
For the static equilibrium response, equality of mixed derivatives gives $\chi_{12}=\chi_{21}$, recovering the two combinations defined above. Parallel and antiparallel fields probe different relative spin fluctuations; the locations of their susceptibility peaks specify the associated spatial modulation.

\bibliography{ref}

\end{document}